\documentclass[%
 reprint,
 amsmath,amssymb,
 aps,
]{revtex4-2}

\usepackage[english]{babel}
\renewcommand{\selectlanguage}[1]{}

\usepackage{graphicx}
\usepackage{dcolumn}
\usepackage{bm}

\usepackage{lineno}
\usepackage{framed}
\usepackage{physics, siunitx}
\usepackage{graphicx}
\usepackage{mathtools}
\usepackage{hyperref}
\usepackage{import}
\usepackage{xifthen}
\usepackage{hyperref}
\usepackage{comment}
\usepackage{enumitem}
\usepackage{twemojis}

\makeatletter
\def\frontmatter@thefootnote{%
  \ifcase\csname c@\@mpfn\endcsname\relax
  \or \twemoji[height=.9em]{evergreen tree}%
  \or \twemoji[height=.9em]{bear}%
  \else \@fnsymbol\csname c@\@mpfn\endcsname
  \fi
}
\makeatother

\begin{document}

\title{Subleading State-Dependence of Generalized Entropy and Primacy of Restricted Quantum Focusing}

\author{Arvin Shahbazi-Moghaddam}
\email{arvinshm@gmail.com}

\affiliation{Leinweber Institute for Theoretical Physics, Stanford, CA 94305, U.S.A.}
 
\author{Patrick Duy Tran}%
 \email{patrick.tran@berkeley.edu}
\affiliation{Leinweber Institute for Theoretical Physics, University of California, Berkeley, California 94720, U.S.A.}%

\date{\today}

\begin{abstract}

We show that the quantum focusing conjecture (QFC) fails in the Minkowski vacuum of brane-world gravity: for a sphere, null deformations that vanish at a point increase the quantum expansion there. The violation occurs for spheres of any size, so it can be realized within local effective field theory. We trace the violation to new state-dependent terms in the generalized entropy, which couple the geometry of the entangling surface to the shape dependence of the von Neumann entropy. These terms invalidate the standard argument that focusing at undeformed points follows from strong subadditivity. We briefly discuss their origin in matter–gravity couplings in the effective action and how to study them in more general theories. Our result supports the primacy of \emph{restricted} quantum focusing, a weaker conjecture that evades our counterexample, has been proven in brane-world settings, and preserves the salient implications of the QFC.
\end{abstract}

\maketitle


\section{Introduction}\label{intro}

In general relativity, the focusing theorem states that gravity focuses light~\cite{Raychaudhuri:1955,Sachs:1961}. More precisely, assuming the null energy condition, the expansion of a congruence of null geodesics does not increase. The theorem has proven instrumental in fundamental results in general relativity such as the Penrose singularity theorem~\cite{Penrose:1965} and the Hawking area theorem~\cite{Hawking:1971tu}. The analogy between the area theorem, which proves that the event horizon area never decreases in time, and the second law of thermodynamics in part motivated the Bekenstein-Hawking entropy $S_{\rm BH}=A/4G_d$, where $A$ is the horizon area and $G_d$ is Newton's constant in $d$ spacetime dimensions~\cite{Bekenstein:1973ur,Hawking:1975vcx,Hawking:1976de}.

Quantum fields, however, violate the null energy condition ubiquitously; for instance, an evaporating black hole loses area through Hawking radiation~\cite{Hawking:1975vcx}. Nevertheless, the classical second law of black hole mechanics admits a quantum gravitational uplift when adding the von Neumann entropy of the radiation to the Bekenstein-Hawking entropy, leading to the \textit{generalized entropy}~\cite{Bekenstein:1973ur}. Let $B$ be a partial Cauchy slice of a $d$-dimensional spacetime. The generalized entropy is
\begin{equation}
    S_{\rm gen}[B]=\frac{A[\partial B]}{4G_d}+S_{\rm ren}[B] +\cdots,\label{Sgen-EG}
\end{equation}
where $A[\partial B]$ is the area of $\partial B$, the boundary of $B$, and $S_{\rm ren}[B]$ is the renormalized von Neumann entropy of matter fields in $B$~\cite{Susskind:1994sm,Fursaev:1994ea,Larsen:1995ax,Jacobson:2012ek,Cooperman:2013iqr}. The ellipsis denotes generic corrections arising in the semiclassical expansion which we discuss in more detail below. The \textit{generalized second law} is a principle of quantum gravity which states that the generalized entropy of the black hole exterior does not decrease in time~\cite{Bekenstein:1974ax, Wall:2011hj}.


\begin{figure}
    \centering
    \includegraphics[width=\linewidth]{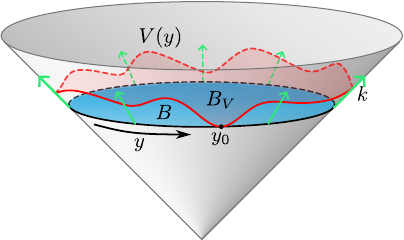}
    \caption{Partial Cauchy surface $B$ (blue); $\partial B$ is parameterized by transverse coordinates $y$. The gray cone is a null hypersurface generated by $k=\partial_v$ (green vectors). The surface $\partial B_V$ (red line) is defined by $v=V(y)$. For $B$ a ball in the Minkowski vacuum, the QFC can be violated at $y_0$ under $V_\lambda(y)$, a monotonic one-parameter family of null deformations, with $V_\lambda(y_0)=0$.}
    \label{fig:qfc}
\end{figure}

In~\cite{Bousso:2015mna}, the authors proposed the quantum focusing conjecture (QFC) as a principle of quantum gravity which, roughly speaking, uplifts classical focusing of null generators to the quantum gravity regime. Let $B$ be a partial Cauchy slice and parameterize $\partial B$ with transverse coordinates collectively denoted by $y$. Let $J^+(B)$ be the causal future of $B$ and $N^+(B)=(\partial J^+(B)\setminus B)\cup\partial B$ be a null hypersurface with affine generators $k=\partial_v$ and $v=0$ on $\partial B$\footnote{There is freedom in the choice of null vectors, e.g. inward vs. outward and past- vs. future-directed. As a conjecture, the QFC applies to each of these choices}. Define a non-negative function $V(y)\geq 0$. The equation $v=V(y)$ defines a new surface $\partial B_V$ (boundary of a new partial Cauchy slice $B_V$) as shown in Figure \ref{fig:qfc}. The \textit{quantum expansion} is defined as
\begin{equation}
    \Theta[V;y]=\frac{4G_d}{\sqrt{h_V(y)}}\fdv{S_{\rm gen}[B_V]}{V(y)},
\end{equation}
where $h_V$ is the determinant of the induced metric on $\partial B_V$.

Let $V_\lambda(y)$ be a family of deformation profiles such that $\partial_\lambda V_{\lambda}(y)\geq 0$. QFC states
\begin{equation}
    \partial_\lambda\Theta[V_\lambda;y]\leq 0,\tag{QFC}\label{QFC}
\end{equation}
i.e., the quantum expansion never increases.

QFC is a powerful constraint in quantum gravity. It has been used to establish the existence of quantum extremal surfaces~\cite{Engelhardt:2014gca,Akers:2019lzs, Brown:2019rox,Engelhardt:2021mue}, which in particular delineate gravitational subregions dual to complementary holographic systems~\cite{Jafferis:2015del,Dong:2016eik} and underlie the derivation of the Page curve for evaporating black holes~\cite{Penington:2019npb,Almheiri:2019psf}, as well as their compatibility with causality~\cite{Akers:2019lzs,Akers:2016ugt}. QFC also implies the quantum Bousso bound~\cite{Strominger:2003br,Bousso:2015mna}, quantum singularity theorems~\cite{Wall:2010jtc,Bousso:2022tdb}, the generalized second law for causal horizons and holographic screens~\cite{Bousso:2015mna,Bousso:2015eda}, and the quantum null energy condition~\cite{Bousso:2015mna,Bousso:2015wca,Balakrishnan:2017bjg,Ceyhan:2018zfg}, among other things.

In~\cite{Shahbazi-Moghaddam:2022hbw}, a weaker condition called the \textit{restricted QFC} (rQFC) was proposed. It is a conditional statement: 
\begin{equation}
    \Theta[V_\lambda;y]=0 \implies \partial_\lambda\Theta[V_\lambda;y]\leq 0.\tag{rQFC}\label{rQFC}
\end{equation} 
It turns out that rQFC is strong enough to replace QFC in its most salient applications, and has been proved in brane-world gravity~\cite{Shahbazi-Moghaddam:2022hbw} and a two-dimensional toy model of gravity~\cite{Franken:2025gwr}. By contrast, QFC lacks a general proof, and its status has been debated. In $d\geq 5$, Ref.~\cite{Fu:2017lps} found violations of QFC under deformations localized at a single point, driven by higher-curvature contributions to the generalized entropy. Ref.~\cite{Leichenauer:2017bmc} argued that these violations are not physical because they disappear once the statement of QFC is properly smeared in the $y$ direction over scales larger than the effective field theory scale which controls the magnitude of the higher-curvature couplings. More recently, explicit counterexamples were constructed in two-dimensional dilaton gravity~\cite{Franken:2025gwr}, but in a regime with no known higher-dimensional uplift. A reliable counterexample to QFC in a higher-dimensional theory has so far been lacking.

In this letter, we report a counterexample to QFC in $d\geq 3$. It is remarkably simple, occurring at any point $\Omega_0$ on a spherical entangling surface in the Minkowski vacuum of the Randall-Sundrum brane-world theory~\cite{Randall:1999vf} (reviewed in Appendix~\ref{BW}) under a deformation profile which vanishes in a neighborhood of $\Omega_0$. Since the quantum expansion is non-zero at $\Omega_0$, this is consistent with rQFC. After presenting the QFC violation in Section \ref{CE}, we track down the term in the generalized entropy functional that leads to the violation in Section \ref{gen-cor}. It turns out to be a correction subleading to the von Neumann entropy term that can be written as an integral on the entangling surface involving its extrinsic curvature and functional derivatives (under the deformation of the entangling surface) of the von Neumann entropy. This is one of an infinite series of such subleading contributions to the $S_{\rm gen}$ functional that are reminiscent of the Dong entropy terms~\cite{Dong:2013qoa} but depend on $S_{\rm ren}$. We provide a systematic derivation in Appendix~\ref{geoRG} using holographic renormalization. The existence of such terms invalidates an argument of~\cite{Bousso:2015mna} that QFC, at points where the deformation vanishes, follows directly from strong subadditivity (SSA) of the von Neumann entropy. We review that argument at the end of Section~\ref{CE}, and in Section~\ref{gen-cor} we show explicitly that the new term is responsible for the violation. This also sheds light on earlier results: apparent violations of subadditivity (SA) and SSA have been reported for holographic entropies in brane-worlds and other cutoff versions of holography~\cite{Lewkowycz:2019xse,Grado-White:2020wlb,Neuenfeld:2023svs}. Our example is analogous to these results. The main conceptual advances are \textit{(i)}~the connection between such violations and violations of QFC and \textit{(ii)}~the identification of their origin in state-dependent terms in $S_{\rm gen}$ beyond $S_{\rm ren}$, to which SSA does not apply. This suggests that such violations need not signal a breakdown of SSA for the matter entropy or a pathology of the underlying theory.



\section{A violation of QFC}\label{CE}

We show that QFC is violated for a ball-shaped region $B$ in the Minkowski vacuum of a $d$-dimensional Randall-Sundrum brane-world~\cite{Randall:1999vf}. We provide a brief review of brane-world theory in Appendix \ref{BW}.

The brane-world scenario provides a particular case of the semiclassical limit of quantum gravity with a large number of matter fields~\cite{Tomboulis:1977jk,FlanaganWald1996,HartleHorowitz1981}. More precisely, we take the double-scaling limit:
\begin{equation}\label{eq-limit}
    G_d\to 0,\qquad c\to \infty,\qquad cG_d\equiv\ell_{\rm s}^{d-2}=\text{fixed},
\end{equation}
where $c$ denotes the effective number of matter fields. This limit has been instrumental in various studies of quantum gravitational phenomena like Hawking evaporation~\cite{Callan:1991dj,PiranStrominger1993,Russo:1992ax,Fiola:1994ir} because it suppresses the quantum fluctuations of the metric while enabling large backreaction from the quantum matter fields. The \emph{species scale} $\ell_{\rm s}$, which is the scale at which physics ceases to be local~\footnote{For example, an infinite series of higher-curvature gravity corrections is generically induced at scale $\ell_{\rm s}$.}, is identified with the AdS radius $\ell=\ell_{\rm s}$ of a higher-dimensional classical spacetime in which the (end-of-the-world) brane lives.

The Minkowski vacuum on the brane-world is particularly simple: it is the end-of-the-world brane in the portion of pure AdS$_{d+1}$ spacetime given, in Poincar\'e coordinates, by
\begin{equation}
    ds^2=\frac{\ell^2}{z^2}\left(dz^2-dt^2+dr^2+r^2d\Omega_{d-2}^2\right),\qquad (z\geq \ell),\label{poincare}
\end{equation}
where $\ell$ denotes the AdS scale or, equivalently, the species scale in the brane-world. The brane is located at $z=\ell$.

The brane-world comes with a natural prescription for computing $S_{\rm gen}[B]$ for a partial Cauchy slice $B$ of the brane spacetime. In vacuum brane-world/AdS$_{d+1}$,
\begin{equation}
    S_{\rm gen}[B]=\frac{A_{d+1}[\gamma_B]}{4G_{d+1}},\label{Sgen-brane}
\end{equation} 
where $A_{d+1}[\gamma_B]$ denotes the area of the minimal bulk extremal surface $\gamma_B$ homologous to $B$, computed in the bulk spacetime~\cite{Emparan:2006ni,Myers:2013lva,Chen:2020uac}.

\begin{figure}
    \centering
    \includegraphics[width=\linewidth]{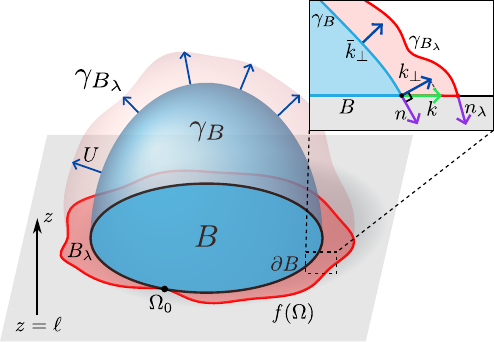}
    \caption{The counterexample involves a spherical partial Cauchy surface $B$ on the Minkowki vacuum brane-world (gray plane); its homologous minimal bulk extremal surface in AdS$_{d+1}$ is $\gamma_B$. The time direction has been suppressed. We deform the ball to $B_\lambda$ using the deformation profile $V_\lambda(\Omega)=\lambda f(\Omega)$ (red line). The extremal surface $\gamma_{B_\lambda}$ is deformed by the vector field $U$ (blue vector). We specify a point $\Omega_0$ receiving no deformation: $f(\Omega_0)=0$. The inset is a cross section near $\partial B$. In the brane, $k$ (green vector) is the outward null vector along which $B$ is deformed. We define $n$ (purple vector) to be the outward conormal of $\partial\gamma_B$ within $\gamma_B$ ($n_\lambda$ defined similarly) and $k_\perp\equiv k-(k\cdot n)n$ (blue vector). $\bar k_\perp$ is the parallel transport of $k_\perp$ along $\gamma_B$.
    }
    \label{fig:counterexample}
\end{figure}

Let $B$ be the ball $r\leq R$ at $t=0$ in the brane. 
Its corresponding extremal bulk surface $\gamma_B$ is the hemisphere~\cite{Ryu:2006bv, Myers:2013lva}
\begin{equation}
t=0,\qquad r^2+z^2=R^2+\ell^2.
\end{equation}
Let $\Omega$ denote the angular coordinates on the $(d-2)$-sphere, our choice of transverse coordinates on $\partial B$. Let $f(\Omega)$ be a smooth, nonnegative function satisfying $f(\Omega_0)=0$ at a specified point $\Omega_0$~\footnote{For instance, $f$ can be a bump function in the polar angle that vanishes in an open neighborhood of $\Omega_0$.}. We consider the deformation profile
\begin{equation}
    t=V_\lambda(\Omega),\qquad r=R+V_\lambda(\Omega),
    \qquad V_\lambda(\Omega)=\lambda f(\Omega),\label{bump-cuts}
\end{equation}
along the outgoing future-directed null cone, with affine generator $k=\partial_t+\partial_r$. We denote the deformed ball by $B_\lambda$, with $B_{\lambda=0}=B$. See Figure \ref{fig:counterexample}.

When the ball is deformed, its associated bulk extremal surface $\gamma_{B_\lambda}$ must evolve accordingly to maintain extremality. We can specify the deformation by a vector field $U$ in the normal bundle of $\gamma_B$.
For the deformed surface to maintain extremality, this vector field must satisfy the \textit{Jacobi equation} \cite{Engelhardt:2019hmr,Shahbazi-Moghaddam:2022hbw}. For the hemisphere $\gamma_B$ in vacuum AdS, this takes the simple form
\begin{equation}
    \left(-D\cdot D+\frac{d-1}{\ell^2}\right)U=0,\label{ball-jacobi}
\end{equation}
where $D$ is the normal-bundle covariant derivative. In the brane, $\partial B$ is deformed by $f(\Omega)k$. Since $U$ is the component of this displacement normal to $\gamma_B$, its Dirichlet boundary value is
\begin{equation}
    U\eval_{\partial\gamma_B}=f(\Omega)k_\perp.
\end{equation}
Here $k_\perp\equiv k-(k\cdot n)n$ and $n$ is the outward unit conormal to $\partial\gamma_B$ within $\gamma_B$. Then define $\bar k_\perp$ as the extension of $k_\perp$ on $\gamma_B$ by parallel transport in the normal bundle ($D\bar k_\perp=0$). See Figure \ref{fig:counterexample}~\footnote{In Poincar\'e coordinates, 
\begin{equation}
\begin{split}
    n&=\frac{\ell\partial_r-R\partial_z}{\sqrt{R^2+\ell^2}},\\
    \bar k_\perp&=\frac{z}{\ell}\left(\partial_t+\frac{R}{R^2+\ell^2}(z\partial_z+r\partial_r)\right).
\end{split}
\end{equation}
}.

The ansatz $U=u\bar k_\perp$ solves Eq. \eqref{ball-jacobi}, where $u$ is a scalar field satisfying the Dirichlet problem
\begin{equation}
    \left(-\nabla_\gamma^2+\frac{d-1}{\ell^2}\right)u=0,\qquad u\eval_{\partial \gamma_B}=f(\Omega),\label{PDE}
\end{equation}
where $\nabla^2_\gamma$ is the Laplacian of the induced metric on $\gamma_B$.

Taking a functional derivative of the area functional in Eq. \eqref{Sgen-brane}, we obtain the quantum expansion of the ball
\begin{equation}
    \Theta[V_{\lambda};\Omega]=\frac{G_d}{G_{d+1}}k\cdot n_\lambda,\label{expansion}
\end{equation}
where $n_\lambda$ is the outward unit conormal to $\partial\gamma_{B_\lambda}$ within $\gamma_{B_\lambda}$. Taking a derivative and using $\partial_\lambda n_\lambda(\Omega_0)\eval_{\lambda=0}=\nabla_nU(\Omega_0)$, we obtain
\begin{equation}
\begin{split}
    \partial_\lambda \Theta[V_\lambda; \Omega_0]\eval_{\lambda=0}&=\frac{G_d}{G_{d+1}}(k\cdot k_\perp)\nabla_nu(\Omega_0)\\
    &=-\frac{(d-2)\ell}{R^2+\ell^2}\nabla_nu(\Omega_0).
\end{split}
\end{equation}

We first notice that Eq. \eqref{PDE} is a scalar elliptic equation. Because $f\geq0$ is not identically zero, the strong minimum principle implies $u>0$ in the interior of $\gamma_B$. Since $u(\Omega_0)=0$, the Hopf boundary lemma implies $\nabla_n u(\Omega_0)<0$. Consequently,
\begin{equation}
    \partial_\lambda\Theta[V_\lambda;\Omega_0]\eval_{\lambda=0}>0,\label{macroscopic-violation}
\end{equation}
a violation of \ref{QFC}.

Some comments are in order. The radius of the ball can be taken arbitrarily large, namely $R\gg \ell$. Therefore, this counterexample can be realized in a regime where the species scale is perturbatively small and the effective local description of the brane-world is accurate. Furthermore, Furthermore, features of the deformation profile can be made arbitrarily large compared with $\ell$,
making the counterexample robust to transverse smearing. (see~\cite{Leichenauer:2017bmc} in response to~\cite{Fu:2017lps}).

It is important that the deformation profile vanishes at $\Omega_0$, as not all deformation profiles violate \ref{QFC}. In fact, a uniform spherical deformation $f(\Omega)=1$ satisfies \ref{QFC}:
\begin{equation}
    \partial_\lambda\Theta[V_\lambda; \Omega]\eval_{\lambda=0}=-\frac{(d-2)R}{(R^2+\ell^2)^{3/2}}<0.
\end{equation}
In fact, taking $f$ to vanish in a neighborhood of $\Omega_0$ demonstrates that the counterexample is a violation of the \emph{off-diagonal QFC}:
\begin{equation}
    \fdv{\Theta[V_\lambda;y]}{V_\lambda(y')}=\frac{4G_d}{\sqrt{h_{V_\lambda}(y)}}\frac{\delta^2 S_{\rm gen}[B_{\lambda}]}{\delta V_\lambda(y)\delta V_\lambda(y')}\leq 0,\qquad (y\neq y').\label{OD-QFC}
\end{equation}
To see why, \ref{QFC} can be written in functional form
\begin{equation}\label{eq-b}
    \partial_\lambda\Theta[V_\lambda;\Omega_0]=\int d\Omega\,f(\Omega)\fdv{\Theta[V_\lambda;\Omega_0]}{V_\lambda(\Omega)}.
\end{equation}
Since $f=0$ in a neighborhood of $\Omega_0$, this implies the integrand has support when $\Omega\neq \Omega_0$, so the functional derivative must be positive for some $\Omega\neq\Omega_0$ for Eq. \eqref{macroscopic-violation} to hold.

This goes against an argument in~\cite{Bousso:2015mna} that the off-diagonal QFC, Eq.~\eqref{OD-QFC}
is an immediate consequence of strong subadditivity (SSA) of von Neumann entropy. That argument \emph{assumes} that the generalized entropy consists of a von Neumann entropy term, plus a sum of terms that are local integrals of curvature invariants on the entangling surface (namely, the Bekenstein-Hawking term followed by Wald/Dong entropy terms from higher curvature gravity~\cite{Wald:1993nt,Dong:2013qoa,Camps:2013zua,Miao:2014nxa}). The local terms vanish under the $y\neq y'$ second functional derivative in Eq.~\eqref{OD-QFC}, resulting in Eq.~\eqref{OD-QFC} being equivalent to the analogous statement with $S_{\rm gen}$ replaced by the von Neumann entropy of the matter fields. The off-diagonal deformation of the von Neumann entropy is nonpositive by SSA~\footnote{This follows from rewriting the second functional derivative in terms of a limit of finite entropy differences $S_{\rm ren}[B_{V+\delta V+\delta V'}]+S_{\rm ren}[B_{V}]-S_{\rm ren}[B_{V+\delta V}]-S_{\rm ren}[B_{V+\delta V'}]\leq 0$ whose sign follows from SSA. See~\cite{Bousso:2015mna}.}.

The brane-world setting gives us a computable framework to check the above assumption about the decomposition of $S_{\rm gen}$. We find, contrary to the assumption, a third category of terms subleading to $S_{\rm ren}$ responsible for the leading contribution to the counterexample above. We now turn to that discussion.

\section{Semiclassical Expansion of the Generalized Entropy}\label{gen-cor}


To understand how we were able to violate the off-diagonal QFC, we must reexamine the terms in $S_{\rm gen}$ Eq. \eqref{Sgen-EG} in a semiclassical expansion (\textit{i.e.} expansion in small species scale).
In brane-world gravity theories, the expansion of $S_{\rm gen}$ is controlled by the AdS/species scale $\ell$. Moreover, $S_{\rm gen}$ defined via Eq.~\eqref{Sgen-brane} can be computed exactly and then expanded order by order in $\ell$. In general,
\begin{equation}
    S_{\rm gen}=c(S_{\rm local}/c+S_{\rm ren}/c + Q)+O(c^0),\label{SSQ}
\end{equation}
where the terms in parentheses are rescaled by $c$ so as to remain finite in the double scaling limit of \eqref{eq-limit}. Here, $S_{\rm local}$ are the Wald/Dong entropies, consisting of an integral over the entangling surface of local intrinsic and extrinsic geometric quantities~\cite{Wald:1993nt,Dong:2013qoa,Camps:2013zua,Miao:2014nxa}. The renormalized entropy appears at $S_{\rm ren}/c=O(\ell^0)$. But a third category with positive powers of $\ell$ remains, which we call $Q$. For example, using the brane-world we can calculate the generalized entropy of a slab in the Minkowski vacuum (see Appendix \ref{BW} for details). When expanded in small $\ell$ it gives an infinite series. Since the slab boundary has no extrinsic curvature, only the first term in this expansion, namely the Bekenstein-Hawking entropy of the slab, belongs to $S_{\rm local}$. This is followed by $S_{\rm ren}$, which is in turn followed by an infinite series in $\ell$. The slab thus provides evidence for previously unaccounted-for $Q$ contributions to $S_{\rm gen}$.

The crux of the violation is $Q$. Fortunately, in brane-world theories, we can obtain the functional form of $Q$, order by order. As we show in Appendix \ref{geoRG}, the leading term in the vacuum is
\begin{equation}
    Q[B]=\frac{\ell^{2}}{2(d-2)}\int_{\partial B}d^{d-2}y\,K^i\fdv{S_{\rm ren}/c}{x^i(y)}+o(\ell^2),\label{Q}
\end{equation}
where $K^i$ is the mean curvature vector of the entangling surface $\partial B$, parameterized by brane coordinates $x^i(y)$.

We are now in a position to dissect the counterexample. We focus our attention on the off-diagonal QFC Eq. \eqref{OD-QFC} at points $\Omega_1\neq \Omega_2$. As mentioned previously, the derivatives in $S_{\rm local}$ vanish since we are performing non-local derivatives. Moreover, spherical entangling surfaces in CFT vacua enjoy the Markov property~\cite{Casini:2017roe, Casini:2018kzx, Casini:2017vbe}
\begin{equation}
    \frac{\delta^2 S_{\rm ren}}{\delta V(\Omega_1)\delta V(\Omega_2)}=0.\label{markov}
\end{equation}
Using Eq. \eqref{Q}, we obtain
\begin{widetext}
\begin{equation}
    \frac{\delta^2Q}{\delta V(\Omega_1)\delta V(\Omega_2)}=\frac{\ell^2}{2(d-2)}\int d\Omega\,\left[\fdv{K^{i}(\Omega)}{V(\Omega_1)}\frac{\delta^2S_{\rm ren}/c}{\delta V(\Omega_2)\delta x^i(\Omega)}+(\Omega_1\leftrightarrow\Omega_2)\right]+o(\ell^2),
\end{equation}
\end{widetext}
where $x^i$ is $r$ or $t$. Other terms vanish by Eq. \eqref{markov} or locality.

Using Eq.~(7) of Ref.~\cite{Faulkner:2015csl}, we obtain: 
\begin{equation}
    \frac{\delta^2 S_{\rm ren}/c}{\delta x^i(\Omega_1)\delta x^j(\Omega_2)}=-\frac{2\pi^2\kappa_d}{(d+1)R^2}\frac{\eta_{ij}}{|\Omega_1-\Omega_2|^{2(d-1)}},\label{spheredef}
\end{equation}
where $|\Omega_1-\Omega_2|$ is the chordal distance on $S_{d-2}$ and $\kappa_d$ is a positive numerical constant defined in Eq. \eqref{TT}. The functional derivatives of $K^i$ work out to be
\begin{equation}
    \fdv{K^i(\Omega)}{V(\Omega_1)}=-\left(\frac{1}{R^2}\nabla^2_{S_{d-2}}+\frac{d-2}{R^2}\delta^i_r\right)\delta^{d-2}(\Omega,\Omega_1),
\end{equation}
where $\nabla^2_{S_{d-2}}$ is the Laplacian on the sphere. Together,
\begin{equation}
    \fdv{\Theta[V_\lambda;\Omega_1]}{V_\lambda(\Omega_2)}\eval_{\lambda=0}=\frac{8\pi^2\kappa_d}{d+1}\frac{\ell^d}{R^{d+2}}\frac{1+o(\ell^0)}{|\Omega_1-\Omega_2|^{2(d-1)}}>0.\label{micro}
\end{equation}
Thus, the off-diagonal QFC is violated everywhere on the sphere. Via Eq.~\eqref{eq-b} this reproduces \eqref{macroscopic-violation}.

\textbf{Discussion.} 
Our counterexample is strikingly simple---a sphere in the Minkowski vacuum---and so is its origin: the generalized entropy contains state-dependent terms, which couple the geometry of the entangling surface to the shape dependence of the von Neumann entropy, and which earlier arguments for QFC implicitly excluded. Furthermore, just as Dong terms follow from applying the squashed cone method to higher-curvature terms in the gravitational action~\cite{Lewkowycz:2013nqa,Dong:2013qoa,Camps:2013zua}, $Q$ should follow from applying it to matter--gravity couplings in the effective action, such as the $R_{ij}\langle T^{ij}\rangle$ term found in Appendix~\ref{geoRG}. We expect such terms to be generic whenever the matter sector has a scale of new physics analogous to the species scale, beyond which it ceases to be a local quantum field theory; in string theory, the string length plays a similar role. We will develop this further in forthcoming work~\cite{RavuriShahbaziMoghaddamTran2027}. Lastly, a central challenge is that, away from extremal surfaces, $S_{\rm gen}$ need not be invariant under field redefinitions. This ambiguity already confronts formulations of the generalized second law beyond linear order~\cite{Hollands:2022fkn,Davies:2022xdq}. Our violation uses the most natural metric and generalized entropy that the brane-world offers, but it does not exclude that a redefinition of $g_{ij}$, together with the corresponding redefinition of $S_{\rm gen}$, yields a quantity that obeys QFC.

\section*{Acknowledgements}

The authors thank Sami Kaya for his collaboration in the early stages of this project. We thank Raphael Bousso, Sami Kaya, and Devayani Ravuri for helpful discussions. ASM is supported by the Department of Energy through awards DE-SC0019380 and DE-FOA0002563, by AFOSR award FA9550-22-1-0098, and by a Sloan Fellowship. PT is supported in part by the Leinweber Institute for Theoretical Physics at UC Berkeley, by the Department of Energy, Office of Science, Office of High Energy Physics through the award DE-SC0025522, by the Department of Energy through QuantISED award DE-SC0019380, and by the National Science Foundation Graduate Research Fellowship under Grant No. DGE-2146752. Any opinions, findings, and conclusions or recommendations expressed in this material are those of the authors and do not necessarily reflect the views of the National Science Foundation.

\section*{AI Use Disclosure}

{The central question and ideas in this letter were formulated by the authors a while ago, though more recently OpenAI's GPT-6.2 Astra was used in the project's development. The authors take full responsibility for its scientific content and conclusions.}

\appendix

\section{Brane-world Gravity}\label{BW}

In AdS/CFT holography and holographic renormalization, an IR cutoff is imposed in the bulk AdS$_{d+1}$ using a cutoff surface $z=\epsilon$, where $z$ is the Fefferman-Graham radial coordinate. The IR divergences as $z\to 0$ computed using the gravitational path integral are canceled using appropriate boundary counterterms. These counterterms are local functionals of boundary data and correspond to the UV counterterms in the dual CFT$_d$~\cite{deHaro:2000vlm}.

Brane-world gravity promotes the cut-off surface to a dynamical brane. The induced boundary terms are now interpreted as induced gravity on the brane, coupled to a holographic ``cut-off'' CFT~\cite{Callebaut:2025thw}. The effective action of the brane-world theory is given by the bulk Einstein gravity action with a brane term:
\begin{equation}
\begin{split}
    I_{\rm bulk}=&\frac{1}{16\pi G_{d+1}}\int d^{d+1}x\,\sqrt{-G}\left(\mathcal R+\frac{d(d-1)}{\ell^2}\right)\\
    &+\frac{1}{8\pi G_{d+1}}\int_{\rm brane} d^dx\,\sqrt{-g}(K-T),
\end{split}
\end{equation}
where $G_{\mu\nu}$ is the bulk metric, not to be confused with the bulk Newton's constant $G_{d+1}$. $\mathcal R$ is the bulk Ricci scalar, and $\ell$ is the AdS radius. $g_{ij}$ is the induced metric on the brane, $K=g^{ij}K_{ij}$ is the trace of the extrinsic curvature tensor, and $T$ is (proportional to) the brane tension.

In the limit where the physical length scales on the brane are much larger than $\ell$, the action can be expanded in terms of brane variables (e.g., intrinsic Ricci scalar $R$):
\begin{equation}
\begin{split}
    I_{\text{bw}}[g]={}&\frac{1}{16\pi G_d}\int d^dx\,\sqrt{-g}\left[R+O(\ell^2 R^2)\right]\\
    &+\Gamma_{\rm mat}[g]+\cdots,
\end{split}\label{bw-action}
\end{equation}
identifying the brane-world Newton's constant
\begin{equation}
    G_d=\frac{d-2}{\ell}G_{d+1}.
\end{equation}
$\Gamma_{\rm mat}[g]$ is the effective action of a holographic CFT on a fixed metric background with a UV cutoff at $1/\ell$, hence the name cut-off CFT.

To quantify the effective number of matter fields $c$, we use the vacuum CFT result~\cite{Osborn:1993cr,Buchel:2009sk}
\begin{equation}
\begin{split}
    \langle T_{ij}(x)T_{kl}(0)\rangle_{\rm conn}=c\frac{\kappa_d}{|x|^{2d}}\left(I_{i(k|}I_{j|l)}-\frac{1}{d}\delta_{ij}\delta_{kl}\right),\\
    I_{ij}\equiv\delta_{ij}-2\frac{x_i x_j}{|x|^2},\quad \kappa_d = \frac{(d-2)\Gamma(d+2)}{8\pi^{1+d/2}(d-1)\Gamma(d/2)}.\label{TT}
\end{split}
\end{equation}
This normalization was chosen so that, through the holographic dictionary, $cG_d=\ell^{d-2}$. In other words, the AdS radius is the species scale for the brane-world theory.

As stated in the main text, $S_{\rm gen}$ for brane regions in the $c\to\infty$ limit can be obtained exactly using Eq. \eqref{Sgen-brane}. One can then expand this in the species scale $\ell$. For example, consider an infinite slab of width $a$. The entropy is a Laurent series in $\ell$; in $d=3$, it is
\begin{equation}
    S_{\rm gen}=c\left[\frac{L}{2\ell}-\xi^2\frac{L}{a}+\frac{4}{3}\xi^4\frac{L}{a^4}\ell^3+\dots\right]+O(c^0),\label{slab}
\end{equation}
where $L\gg a$ is an IR regulator in the transverse direction and $\xi=\sqrt{\pi}\Gamma(\frac{3}{4})/\Gamma(\frac{1}{4})$. The first term in the brackets is the familiar Bekenstein-Hawking area formula. The second term is $S_{\rm ren}/c$ since it appears at $O(\ell^0)$. Of interest is an $O(\ell^3)$ term. It cannot be a Wald/Dong entropy since the slab has vanishing extrinsic curvature. Therefore, it must be a $Q$ term. In Appendix \ref{geoRG}, we provide a functional definition for this term.

For completeness, we state $S_{\rm gen}$ for a ball of radius $R$ in general dimensions, exact in $R/\ell$ to leading order in $c$:
\begin{equation}
    S_{\rm gen}=c\frac{(d-2)\,\pi^{(d-1)/2}}
        {4\Gamma\left(\frac{d+1}{2}\right)}
\left(\frac{R}{\ell}\right)^{d-1}{}_2F_1\left(
  \begin{matrix}
    \tfrac{1}{2},\tfrac{d-1}{2} \\[2pt]
    \tfrac{d+1}{2}
  \end{matrix}
  ;-\frac{R^2}{\ell^2}
\right).\label{ball}
\end{equation}

\section{Geometric RG Flow}\label{geoRG}

Through holographic renormalization, the renormalization of generalized entropy obtains a geometric interpretation. We analyze this geometric RG flow using the Hamilton–Jacobi formalism~\cite{Jackson:2013eqa}. Consider vacuum AdS$_{d+1}$ with Poincar\'e metric Eq. \eqref{poincare}. We can parameterize a general entangling surface at each radial slice $z$ by $x^i(y)$, where $y$ are transverse coordinates along the brane. Then $S_{\rm gen}$ is given by extremizing the entropy functional
\begin{equation}
    \mathcal S[x,z]=\frac{\ell^{d-1}}{4G_{d+1}}\int\frac{dz}{z^{d-1}}\int d^{d-2}y\,\sqrt{h}\sqrt{1+\dot{x}_i\dot{x}^i}.
\end{equation}
Here, $h_{\alpha\beta}=\eta_{ij}\partial_\alpha x^i\partial_\beta x^j$ is the induced metric on a constant $z$ surface and $\dot{x}\equiv\partial_z x$. We choose the gauge such that $\partial_z x^i\partial_\alpha x_i=0$. 
The Hamilton--Jacobi equation reads
\begin{widetext}
\begin{equation}
\begin{split}
    \partial_z\mathcal S&=-\frac{\ell^{d-1}}{4G_{d+1}}\frac{1}{z^{d-1}}\int d^{d-2}y\,\sqrt{h}\left[1-\left(\frac{4G_{d+1}}{\ell^{d-1}}z^{d-1}\right)^2\frac{1}{\sqrt{h}}\fdv{\mathcal S}{x^i}\frac{1}{\sqrt{h}}\fdv{\mathcal S}{x_i}\right]^{1/2}\\
    &=-\frac{1}{4G_{d+1}}\left(\frac{\ell}{z}\right)^{d-1}\int d^{d-2}y\,\sqrt{h}+2G_{d+1}\left(\frac{z}{\ell}\right)^{d-1}\int d^{d-2}y\frac{1}{\sqrt{h}}\fdv{\mathcal S}{x^i}\fdv{\mathcal S}{x_i}+\dots\label{HJ}
\end{split}
\end{equation}
\end{widetext}
The expansion in the second line is valid when the entangling surface varies slowly in $z$, which is true for a large entangling surface compared to $\ell$. 

For brane-world gravity, we will see that we can construct $S_{\rm gen}$ order-by-order in $\ell$. Suppose we have specified a large partial Cauchy surface $B$ on the brane at $z_{\rm brane}=\ell$. To zeroth order in $\delta\mathcal S/\delta x^i$, we obtain the area law
\begin{equation}
    \mathcal S=\frac{A[\partial B]}{4G_d}\left(\frac{\ell}{z}\right)^{d-2}+S_{\rm ren}+\dots,\label{Slead}
\end{equation}
where $S_{\rm ren}$ is an integration constant that is universal in RG flow, hence its interpretation as the renormalized CFT entropy. Evaluating at $z=\ell$, we get $S_{\rm gen}$ for brane-world gravity~\footnote{For even $d$, Eq. \eqref{Slead} contains a logarithmic term $\log(\mu z)$, where $\mu$ is the renormalization scale. For example, in $d=4$, Eq. \eqref{dong} should be 
\begin{equation}
    \frac{\ell^2}{16G_4}\log(\mu z)\int_{\partial B}d^{d-2}y\,\sqrt{h}K_iK^i.\label{dong-rg}
\end{equation}
The $\mu$-dependence of this local term cancels that of $S_{\rm ren}$ for even $d$.}.

We then plug Eq. \eqref{Slead} into Eq. \eqref{HJ} to obtain $\mathcal S$ at second order in $\delta\mathcal S/\delta x^i$, and then evaluate at $z=\ell$. This produces three terms of interest. The first is a local Wald/Dong entropy for $d\neq 4$ (see Eq. \eqref{dong-rg} for $d=4$):
\begin{equation}
    -\frac{\ell^2}{8(d-2)(d-4)G_d}\int_{\partial B} d^{d-2}y\,\sqrt{h} K_iK^i,\label{dong}
\end{equation}
where $K_i=h^{-1/2}\delta A/\delta x^i$ is the mean curvature.

The first term that contributes to $Q$ is
\begin{equation}
    \frac{\ell^2}{2(d-2)}\int_{\partial B} d^{d-2}y\,K^i\fdv{S_{\rm ren}/c}{x^i}.\label{Q1}
\end{equation}
This is the term of interest in the main text that leads to a violation of QFC.

For completeness, the second contribution to $Q$ is
\begin{equation}
    \frac{2\ell^{d}}{d(d-2)}\int_{\partial B} d^{d-2}y\,\frac{1}{\sqrt{h}}\fdv{S_{\rm ren}/c}{x^i}\fdv{S_{\rm ren}/c}{x_i}
\end{equation}
at the same order in the Hamilton-Jacobi expansion. This term does not involve any entangling surface extrinsic curvatures. For entangling surfaces like the ball, this is subleading. However, for a slab, which has no extrinsic curvature, this is the first contribution to $Q$ (see Eq. \eqref{slab}). One can continue this procedure to arbitrary order in $\ell$ to obtain additional local and $Q$ terms.

Geometric RG flow also allows one to construct the brane-world effective action in a semiclassical expansion~\cite{deBoer:1999tgo,Jackson:2013eqa}. If $\Gamma_{\rm bw}[g]$ is the effective action associated with brane metric $g$, then
\begin{equation}
    \Gamma_{\rm bw}[g]=I_{\rm grav}[g]+\Gamma_{\rm ren}[g]+\Gamma_Q[g]+O(c^0),
\end{equation}
where $I_{\rm grav}$ denotes the purely local gravity action, including higher-curvature couplings. $\Gamma_{\rm ren}$ is the renormalized CFT effective action on a fixed classical background $g$. $\Gamma_Q$ denotes irrelevant terms, generated by fields above the species energy scale. All three appear at $O(c)$. Comparing with Eq. \eqref{bw-action}, the effective action of the cut-off CFT can be written as $\Gamma_{\rm mat}=\Gamma_{\rm ren}+\Gamma_Q$. 

$\Gamma_{\rm bw}[g]$ obeys a similar Hamilton-Jacobi equation, for which we can generate terms order by order in $\ell$. In brane-world gravity, we find the first term in the $\ell$ expansion of $\Gamma_Q$ is
\begin{equation}
    \frac{\ell^2}{2(d-2)}\int d^dx\,\sqrt{-g}R_{ij}\langle T^{ij}\rangle,
\end{equation}
where
\begin{equation}
    \langle T^{ij}\rangle = \frac{2}{\sqrt{-g}}\fdv{\Gamma_{\rm ren}}{g_{ij}}
\end{equation}
is the expectation value of the renormalized stress-energy tensor of the CFT~\footnote{A term proportional to $\int d^dx\,\sqrt{-g}R\langle {T^i}_i\rangle$ also appears. For CFTs, $\langle{T^i}_i\rangle$ famously vanishes in odd dimensions and is a Weyl anomaly in even dimensions. The Weyl anomaly is a local geometric term, so it can be interpreted as $I_{\rm grav}$~\cite{Callebaut:2025thw}.}. This begins to elucidate the origin of the $Q$ terms. Similarly to how $S_{\rm local}$ and $S_{\rm ren}$ come from $I_{\rm grav}$ and $\Gamma_{\rm ren}$, respectively, $Q$ comes from $\Gamma_Q$ by performing a replica path integral. This gives a procedure for defining $Q$ beyond brane-world gravity, which will be the focus of forthcoming work~\cite{RavuriShahbaziMoghaddamTran2027}.

\bibliography{biblio}

\end{document}